\documentclass[12pt,a4paper,final]{iopart}
\usepackage{graphicx} 
\usepackage{iopams}
\usepackage{xcolor}
\usepackage[breaklinks=true,colorlinks=true,linkcolor=blue,urlcolor=blue,citecolor=blue]{hyperref}
\usepackage[export]{adjustbox}
\usepackage{multirow, booktabs} 
\usepackage{tabularx}
\usepackage{orcidlink}
\usepackage{amssymb}

\usepackage{array}
\newcommand{\PreserveBackslash}[1]{\let\temp=\\#1\let\\=\temp}
\newcolumntype{C}[1]{>{\PreserveBackslash\centering}p{#1}}
\newcolumntype{R}[1]{>{\PreserveBackslash\raggedleft}p{#1}}
\newcolumntype{L}[1]{>{\PreserveBackslash\raggedright}p{#1}}
\usepackage{url}
\usepackage{doi}

\newcommand{\ls}[1]

\begin{document}
\title[]{
Reconstructing LIGO calibration errors and uncertainty over a broad frequency range using neural networks}

\author{D.~Bhattacharjee$^1$\,\orcidlink{0000-0001-6623-9506},  
M.~Wade$^1$\,\orcidlink{0000-0002-5703-4469},
L.~Wade$^1$ }
\address{$^1$Kenyon College, Gambier, USA}

\ead{bhattacharjee1@kenyon.edu, wadem@kenyon.edu, wadel@kenyon.edu}

\begin{abstract}
As sensitivities improve and more detectors are added to the global
network of gravitational wave observatories, providing well-calibrated gravitational-wave data at a low latency is becoming increasingly important. In this paper, we propose using a neural network regressor to predict the systematic errors in reconstructed strain data from Advanced LIGO detectors. This will pave the way for calibration uncertainty analyses that are more robust to the changes in the interferometer than the current quasi-static method and near real-time correction of measured systematic errors, thus improving calibration accuracy. Since the predictability of the model depends on the training set used, we constructed three different data sets on which to train our model. The regressor model,  Calibration Uncertainty Regression Neural Network (CURNN), is able to learn and predict the systematic error curves with a maximum median error of $\sim 3\,\%$ in magnitude and $\sim 3 $ degrees in phase in the worst case scenario, where the training data set was not truly representative of the curves it was trying to predict. The case where the training set was synthetically constructed from a set of physical measurements, the prediction errors are much smaller. This method can facilitate real-time systematic error correction in the strain reconstruction,
enabling calibration with higher accuracy.

\end{abstract}

\maketitle

\section{Introduction}
\label{sec:Intro}

The Advanced Laser Interferometer Gravitational-Wave Observatory (LIGO) comprises two km-scale enhanced Michelson interferometers with quadruple suspension systems, located in Hanford, Washington and Livingston, Louisiana, sensitive to length variations $\sim 10^{-21}$ m \cite{AdvLIGO}. LIGO, along with its counterparts Virgo in Italy \cite{AdvVirgoPaper} and KAGRA in Japan \cite{kagradet2}, recently concluded its fourth observing run (O4) on November 18, 2025 \cite{GWTC5}. 
Successive upgrades have significantly improved the sensitivity~\cite{LIGOO4performance, O4DetChar} of the LIGO-Virgo-KAGRA (LVK) network~\cite{DetNetwork}, increasing the detection rate of gravitational waves (GWs) from compact binary coalescences (CBCs) since the first direct GW detection in 2015 \cite{GW150914}, and greatly expanding the scientific reach of gravitational-wave astronomy.
To date, the LIGO-Virgo-KAGRA (LVK) network has detected nearly 400 candidate compact binary coalescence (CBC) events \cite{GWTC5}, providing valuable insights into the properties of compact objects \cite{GWTC5Pop}, enabling tests of general relativity, and contributing to cosmological measurements \cite{GWTC5CosmoTGR}.
The loudest O4 event, GW250114, with network matched-filter SNR 80, provided a test for the Kerr nature of the remnant and validated Hawking's area law for the first time using GWs \cite{GW250114HAL, GW250114BHS}.  
Since network calibration uncertainty directly affects accurate distance estimation to the GW sources and sky localization, providing high fidelity calibration in low latency is imperative for rapid electromagnetic follow up efforts for multi-messenger astronomy. 
In 2017, the LIGO and Virgo collaborations, together with over seventy electromagnetic observatories, reported the multi-messenger observation of a binary neutron star inspiral \cite{GW170817}.  
Although with insufficient precision to resolve the tension between the results reported by the {\em{Planck}} \cite{planck} and the {\em {SHoES}} \cite{shoes} collaborations, these observations enabled an independent measurement of the Hubble parameter using GWs for the first time \cite{hubble}.
This result was constrained by the signal-to-noise ratio (SNR) rather than calibration accuracy.
However, with high-SNR signals already being detected and improved network sensitivity in the future observing runs, providing well-calibrated GW data at low latency and high fidelity for rapid source parameter estimation and further GW science becomes increasingly crucial\,\cite{astrocal}.

\begin{figure}[ht]
\begin{center}
\includegraphics[trim= 12cm 6cm 8cm 6cm, clip=true, width = 1.2\textwidth]{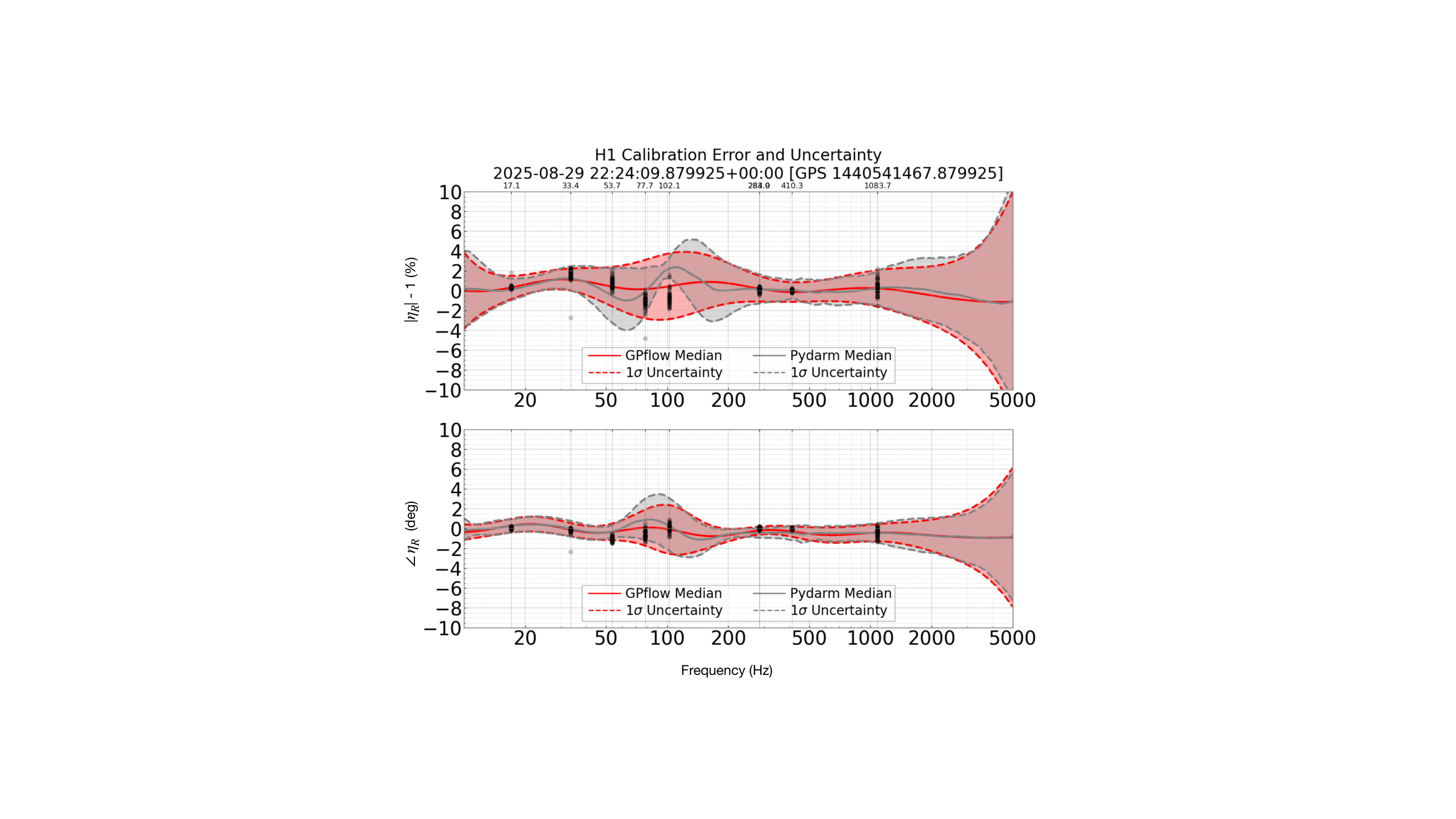}
\caption{Example of variations in O4 calibration systematic error and uncertainty for H1. The gray solid curve represents median error between the \textbf{pyDARM} model of the interferometer response and the swept-sine measurements while the colored gray region represents the 1-$\sigma$ uncertainty. The black dots denote the continuous systematic error measurements at Pcal line frequencies. Solid red line is the median systematic error estimate that includes the continuous systematic error measurements (black dots). The red colored region is the 1-$\sigma$ uncertainty on the median systematic error. The discrepancy between the pyDARM predicted gray curves and the red curves stem from the fact that the red curves include information from the monitoring-lines (black dots). These estimates are generated at an hourly cadence. }
\label{fig:CalSysErr}
\end{center}
\end{figure}

Calibration is the process of converting raw, digitized output of the photodetector on the anti-symmetric port of the interferometer into a time series of dimensionless GW strain data.  
GW strain, $h$, is defined as the ratio of the differential arm (DARM) length variations and the average interferometer arm length, almost 4~km for LIGO detectors.
Reconstruction of $h$ requires an accurate and precise model of the detector's response to DARM variations \cite{GW150914Cal, Tuyenbayev:2017tdcf, Viets:2018hoft, Wade:2022tdfilters}. 
Systematic error is the deviation of the reconstructed detector response from the true detector response at a given time \cite{CalO1O2, LilliO3systematic}.  
The first step in the calibration process, is to construct a quasi-static reference model of the detector response to DARM variations using an absolute calibration reference. 
LIGO detectors employ Photon calibrators (Pcals), that use photon radiation pressure to provide absolute calibration \cite{NEWRAD, O3PcalPaper, RSIpaper}. 
The time-dependence of the response is tracked by continuous measurements of the response using Pcal-induced fiducial displacements at strategically selected frequencies in order to minimize any disturbances to the collection of astrophysical signals \cite{Wade:2025tgt}. 
These narrow-band Pcal-induced fiducial displacements are known as ``Pcal lines."
To track the temporal variations in the model of the detector response, and to update the model parameters, calibration errors, and uncertainty as and when required, regular swept-sine measurements are performed when the LIGO Hanford (H1) and Livingston (L1) interferometers are operating in a nominal low noise state but out of observing.
Then a probability distribution of the errors between the model and the measurements after correcting for the time-dependence in the model parameters is computed.  
The median of this distribution represents the systematic error estimate of what is left uncorrected in the reconstructed $h$.
The final frequency-dependent, complex-valued systematic error of the detector response, and thus the systematic error in reconstructed $h$, is defined as
\begin{equation}
    \eta_{R} = \frac{R}{R^{(model)}},
    \label{eq:etaR}
\end{equation}
where $R$ is the response function computed from the measurements and $R^{(model)}$ is the reference model of the detector response. 
The accuracy and precision of reconstructed $h$ is quantified by estimating the upper and lower 68\% confidence interval bounds on $\eta_{R}$ and uncertainty for each detector response.
The relative error in the response function, $\eta_{\textrm{R}}-1$, 
shown in \fref{fig:CalSysErr} is an example of the calibration uncertainty at an instance in O4. 
The Pcal lines allow us to directly measure $\eta_{\textrm{R}}$ by constructing the transfer function between the Pcal injection and the reconstructed strain.
The aforementioned are the broad steps followed in generating calibrated GW strain data. The details of the systematic error analysis and its uncertainty estimate has been discussed in Refs.~\cite{CalO1O2, LilliO3systematic, MaddiePaper}. 

The existing calibration uncertainty analysis method relies on a quasi-static reference model that has to be updated every time the interferometer changes. 
With every model update, the steps to generate $\eta_{\textrm{R}}$ described previously is repeated.
An hourly calibration systematic error and uncertainty is generated, similar to \fref{fig:CalSysErr}, that includes our most up to date understanding of the interferometer and incorporates the continuous systematic error measurements at Pcal line frequencies (red curves in \fref{fig:CalSysErr}). 
These hourly estimates are generated using a Python-based LIGO calibration package called \textbf{pyDARM} \cite{pydarm}. 
This software is used to model all aspects of the DARM loop, such as the quadruple pendulum dynamics and the optical cavity response, as well as interact with control room computers to facilitate measurements and model updates during observing runs. 
 
The gray curves in \fref{fig:CalSysErr} represent the relative error between the latest \textbf{pyDARM} model of the interferometer response and the swept-sine measurements while the black, extended dots denote the continuous $\eta_{\textrm{R}}$ measurements at Pcal line frequencies performed over the hour. 

The released O4 calibrated strain data and the calibration error and uncertainty estimates are publicly available \cite{O4data, O4uncert}.
The current measured systematic errors are not being corrected for in the reconstruction of strain pipeline since the measurements take a few minutes to be performed while the low-latency calibration is available in a few seconds. 
In this paper, we propose an alternate method in which we build and train a neural network regression algorithm on uncertainty curves of the response function with the Pcal line frequencies as input to predict the uncertainty over broadband
frequencies.
Once trained using the existing uncertainty measurement data, this method will be able to predict calibration systematic error over a broad frequency range that compensates for systematic error directly within the low-latency calibration infrastructure.

\section{Calibration Uncertainty Regression Neural Network}
\label{sec:method}
\begin{figure}[ht]
\begin{center}
\includegraphics[trim= 0cm 0cm 0cm 0cm, clip=true, width = 0.8\textwidth]{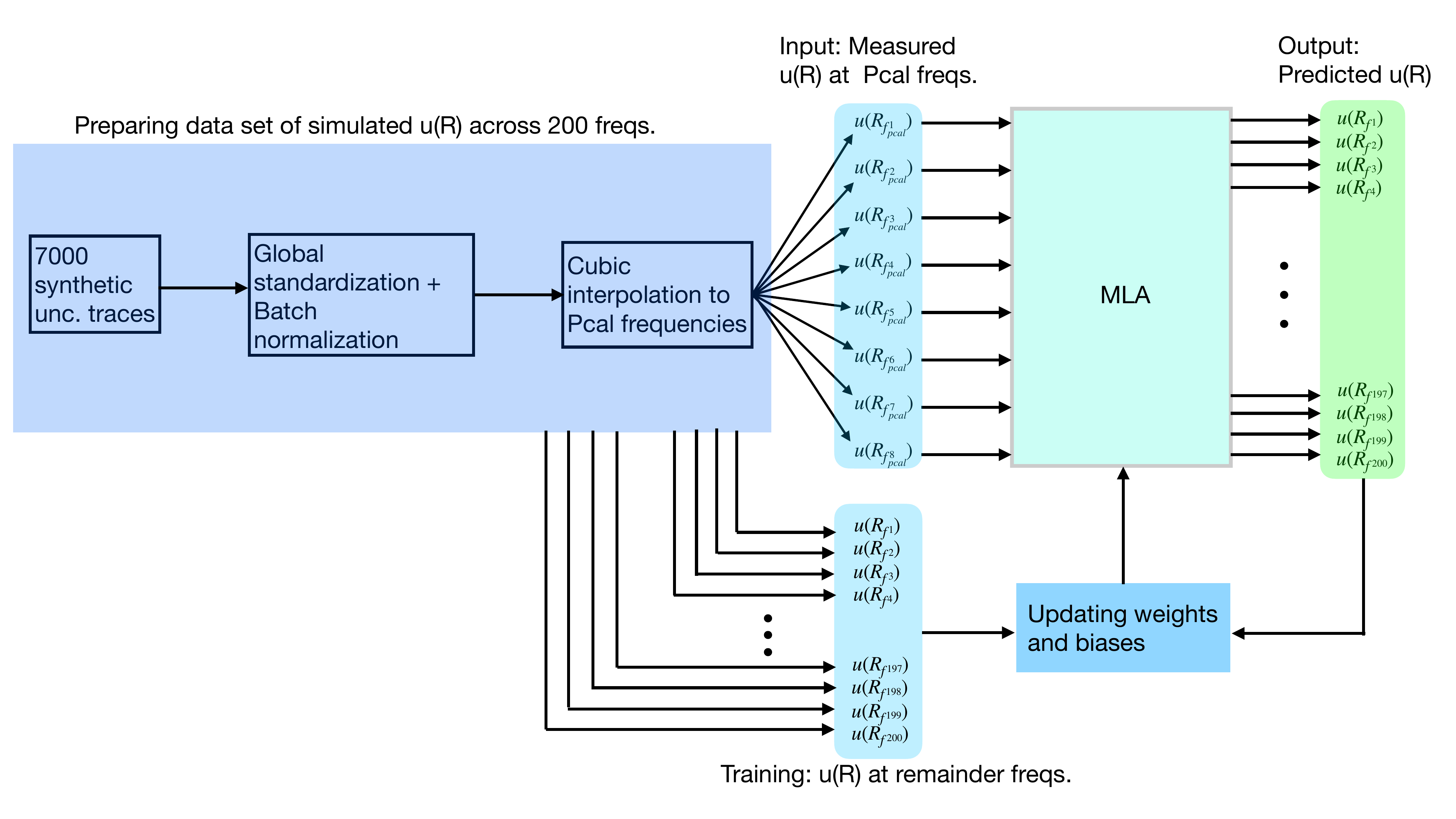}
\caption{Schematic diagram of the processes involved in building and training the machine learning algorithm, CURNN. 7000 response uncertainty traces are simulated to build a dataset. It is then standardized using the training set's global mean and standard deviation and batch normalized. Since the frequencies in the dataset do not always match with the Pcal line frequencies, cubic interpolation is applied to estimate the response uncertainty at Pcal line frequencies, which is then used as an input to CURNN. The response uncertainties at the remainder frequencies are used to train the model. The output of the model predicts the response uncertainties at the training frequencies, used to update the weights and biases recursively.    }
\label{fig:MLA_Flowchart}
\end{center}
\end{figure}

In this work, we propose a near-realtime method for estimating the calibration systematic error using a neural network regressor, known as the Calibration Uncertainty Regression Neural Network (CURNN).
The neural network, a computational model inspired by the human brain, is composed of a layered network of interconnected nodes (artificial neurons) to process data, learn complex patterns and make predictions~\cite{ANNs}.  
Neurons receive input, apply weights and biases, and use an activation function to determine output.
CURNN is a multi-output, feedforward neural network model built using TensorFlow~\cite{TensorFlow} and Keras~\cite{keras}, and predicts calibration response function uncertainty at broadband output frequencies, with the measured systematic error at Pcal excitation frequencies as inputs. 
Neural networks require large training datasets to learn from. 
The CURNN is trained using  systematic errors at the eight Pcal line frequencies that have been popped out from a large synthetic dataset. 
After learning the pattern, it predicts on $\sim$ 200 other frequencies ranging between 10~Hz - 1200~Hz. Figure \ref{fig:MLA_Flowchart} schematically demonstrates all the steps involved in constructing the simulated data and training the machine learning algorithm (MLA).

Since an MLA's performance depends on training data, various methods for generating training datasets of calibration systematic errors were explored.  
The performance of CURNN trained on each dataset was evaluated using two different ways.  
First, we used a 20\% held-out testing dataset from the training dataset.  
This validated how well CURNN was able to learn patterns present in its training data.
Results from this validation step with 20\% held-out test can be found in \ref{app:8020split}.
Next, we tested CURNN's performance on systematic errors derived from the transfer function between reconstructed strain and swept-sine Pcal measurements, which represent the true broadband systematic error of the interferometer at various points throughout O4. 
The prediction error between CURNN's output and this test dataset demonstrates CURNN's ability to  reproduce calibration systematic error curves representative of reality.

\begin{figure}[ht]
\begin{center}
\includegraphics[trim= 0cm 0cm 4cm 0cm, clip=true, width = 0.9\textwidth]{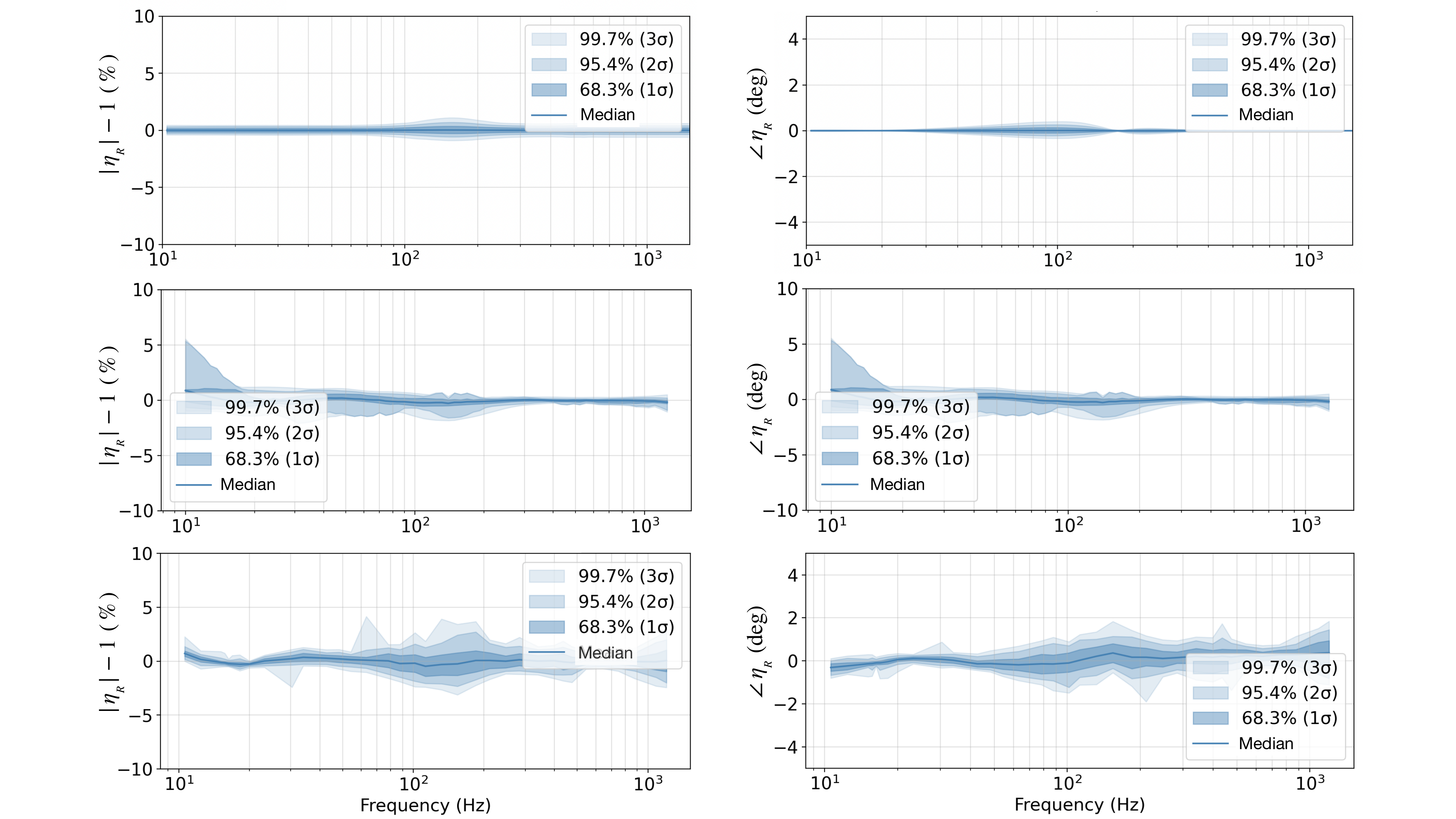}
\caption{Magnitude in percent (left column) and phase in degrees (right column) of the complex-valued $\eta_R$ for L1 to train the CURNN model constructed three different ways: \textit{Top panel} - Using \textbf{pyDARM} to generate 7,000 instances from 7 different epochs. \textit{Mid panel} - Extracting the median error from the uncertainty files generated throughout O4. \textit{Bottom panel} - Using KDE to augment the swept-sine measurements into a denser distribution. The solid line }
\label{fig:Data}
\end{center}
\end{figure}

For the first training dataset, we made use of \textbf{pyDARM} to generate 7,000 instances of complex-valued $\eta_R$ for each of the two detectors, drawing 1,000 samples from seven different epochs during O4.
The frequency spacing in the constructed dataset did not always exactly match the Pcal line frequencies. 
Cubic interpolation was applied to estimate the systematic errors at the exact Pcal line frequencies so that the values can be used as input for the model to be trained on. 
This dataset incorporates the time dependent variations in the interferometer model. 
The top panel of \fref{fig:Data} shows the magnitude (left) and phase (right) distributions of $\eta_R$ constructed using \textbf{pyDARM} for L1 as an example.

The second training dataset was pulled from the hourly-generated systematic error and uncertainty curves that were produced throughout O4 (example shown in \fref{fig:CalSysErr}). 
The median systematic error (red solid line in \fref{fig:CalSysErr}) is extracted from the archived data and used for constructing the training dataset \cite{O4uncert}. 
The median systematic error and $\pm 1-\sigma$ uncertainty information is used by other groups for parameter estimation from detected signals.
This dataset represents the most up-to-date understanding of the interferometer and incorporates the continuous, real-time systematic error measurements at specific frequencies by computing the transfer function between the Pcal-injected signal and reconstructed strain data \cite{MaddiePaper}. 
The mid-panel of \fref{fig:Data} shows the magnitude (left) and phase (right) distributions of $\eta_R$, constructed by extracting the median systematic error, used to train the neural network for L1.

Finally, a third training dataset was generated by estimating the parent distribution of the swept-sine Pcal calibration measurements and drawing new samples from it, thereby augmenting sparse real data into a denser training set using Kernel Density Estimation (KDE)~\cite{KDE}. More details on KDE can be found in \ref{app:KDE}. 
A more detailed description of the constructed training and testing dataset is given in \ref{sec:method}.
The bottom panel of \fref{fig:Data} shows the magnitude (left) and phase (right) distributions of $\eta_R$ synthesized from O4 swept-sine measurements using the KDE method.

In figure \ref{fig:Data}, the error in magnitude of the response function is shown as $\eta_R - 1$ and phase is in degrees, similar to the errors shown in \fref{fig:CalSysErr}. 
Similar data sets were constructed for training the neural network for H1 as well and are shown in~\ref{app:8020split}.
CURNN was trained on all of the training datasets shown in \fref{fig:Data}.   

All of the training and testing datasets were standardized using the training set's global mean and standard deviation to improve the efficiency of the model. 
The datasets were also batch normalized for faster convergence.
The various key components of the architecture of the Multi-Layer Perceptron (MLP) such as hidden layers, activation function, loss function, etc. were optimized  using Keras Tuner's hyperband algorithm~\cite{kerastuner}.  
 
The accuracy of CURNN's predictions was determined by comparing the predicted error curves to the systematic error derived from the transfer function between the reconstructed strain data from O4 and swept-sine Pcal measurements.
The key results from this study are presented in \sref{sec:results}.

\section{Key results}
\label{sec:results}

In this section, we present the prediction error from CURNN's output when tested against the swept-sine measurements performed during O4 and tagged as `valid' for the three different training datasets for both H1 and L1, described above. 
We evaluate the prediction error as the magnitude ratio and the phase difference between the predicted and measured complex-valued uncertainty curves from 10 to 1200 Hz. 
This test serves as a study of the network's ability to accurately predict measured calibration systematic error in different training scenarios. 
For all the figures in this section, red curves denote results for the H1 detector while blue curves denote results for the L1, and top panels denote results for the magnitude ratio between the predicted and measured uncertainty curves while bottom panels denote the phase difference.

\begin{figure}[ht]
\begin{center}
\includegraphics[trim= 0cm 0cm 0cm 0cm, clip=true, width = 0.8\textwidth]{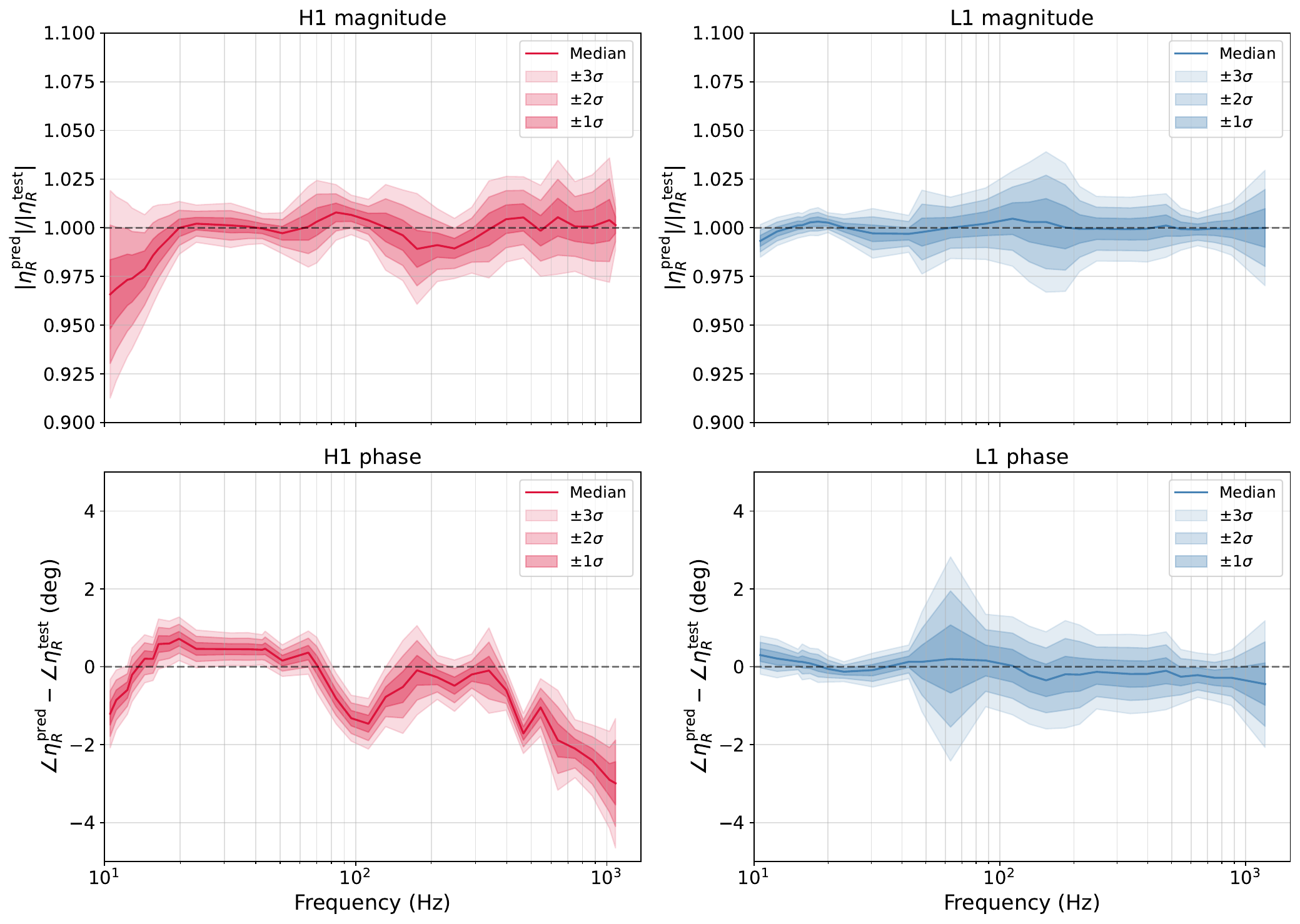}
\caption{ Prediction errors in calibration systematic  uncertainty, $\eta_{_{R}}$, for both H1 (red) and L1 (blue) detectors. A distribution of $\eta_{_{R}}$, simulated using \textbf{pyDARM}, is used as the training set and the valid swept-sine measurements performed during the O4 run is used as the testing set. The top panels demonstrate the relative error in between the predicted and testing magnitude curves of $\eta_{_{R}}$. The bottom panels demonstrate the difference between the predicted and testing sets in degrees of phase of $\eta_{_{R}}$. }
\label{fig:Sim_Meas}
\end{center}
\end{figure}

Figure \ref{fig:Sim_Meas} shows the median prediction error (solid curve) and the 1-$\sigma$, 2-$\sigma$, and 3-$\sigma$ uncertainty regions for the predicted error when CURNN was trained on the first training dataset constructed using \textbf{pyDARM}.
We see relatively large errors in the predicted calibration systematic error when CURNN is trained using this training dataset.  
This suggests that calibration uncertainties simulated using \textbf{pyDARM} do not fully statistically represent the measured uncertainties derived from the O4 swept-sine Pcal measurements..

\begin{figure}[ht]
\begin{center}
\includegraphics[trim= 0cm 0cm 0cm 0cm, clip=true, width = 0.8\textwidth]{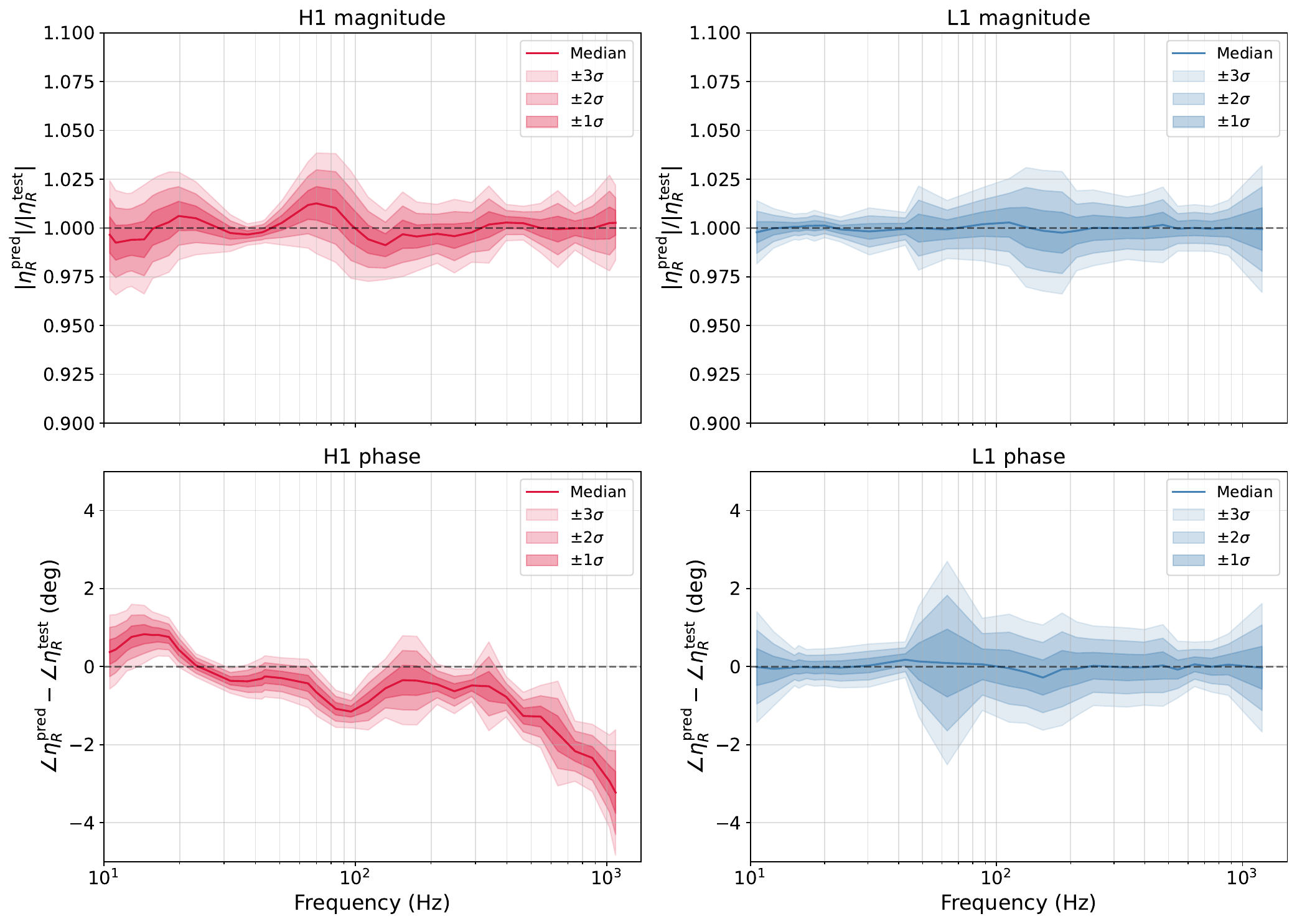}
\caption{ Prediction errors in calibration systematic  uncertainty, $\eta_{_{R}}$, for both H1 (red) and L1 (blue) detectors. The training set is constructed from the median of the calibration systematic error and uncertainty generated in an hourly
cadence. The swept-sine measurements are used as the testing set. The top panels demonstrate the relative error in magnitude of $\eta_{_{R}}$ between the predicted and testing curves. The bottom panels demonstrate the difference in phase of $\eta_{_{R}}$ between the predicted and testing sets in degrees. }
\label{fig:O4_Meas}
\end{center}
\end{figure}

The prediction errors on calibration uncertainty when training on the dataset, constructed by extracting the median error in magnitude and phase from the distribution of $\eta_{_{R}}$ from each of the archived hourly error estimates generated throughout the O4 run are shown in \fref{fig:O4_Meas}. 
This result suggests that the archived hourly calibration error estimates from O4, that is used for astrophysical source parameter estimation when a GW signal is detected, are better statistical representations of the measured systematic error from O4 swept-sine Pcal measurements than solely \textbf{pyDARM} simulated uncertainties.

\begin{figure}[ht]
\begin{center}
\includegraphics[trim= 0cm 0cm 0cm 0cm, clip=true, width = 0.8\textwidth]{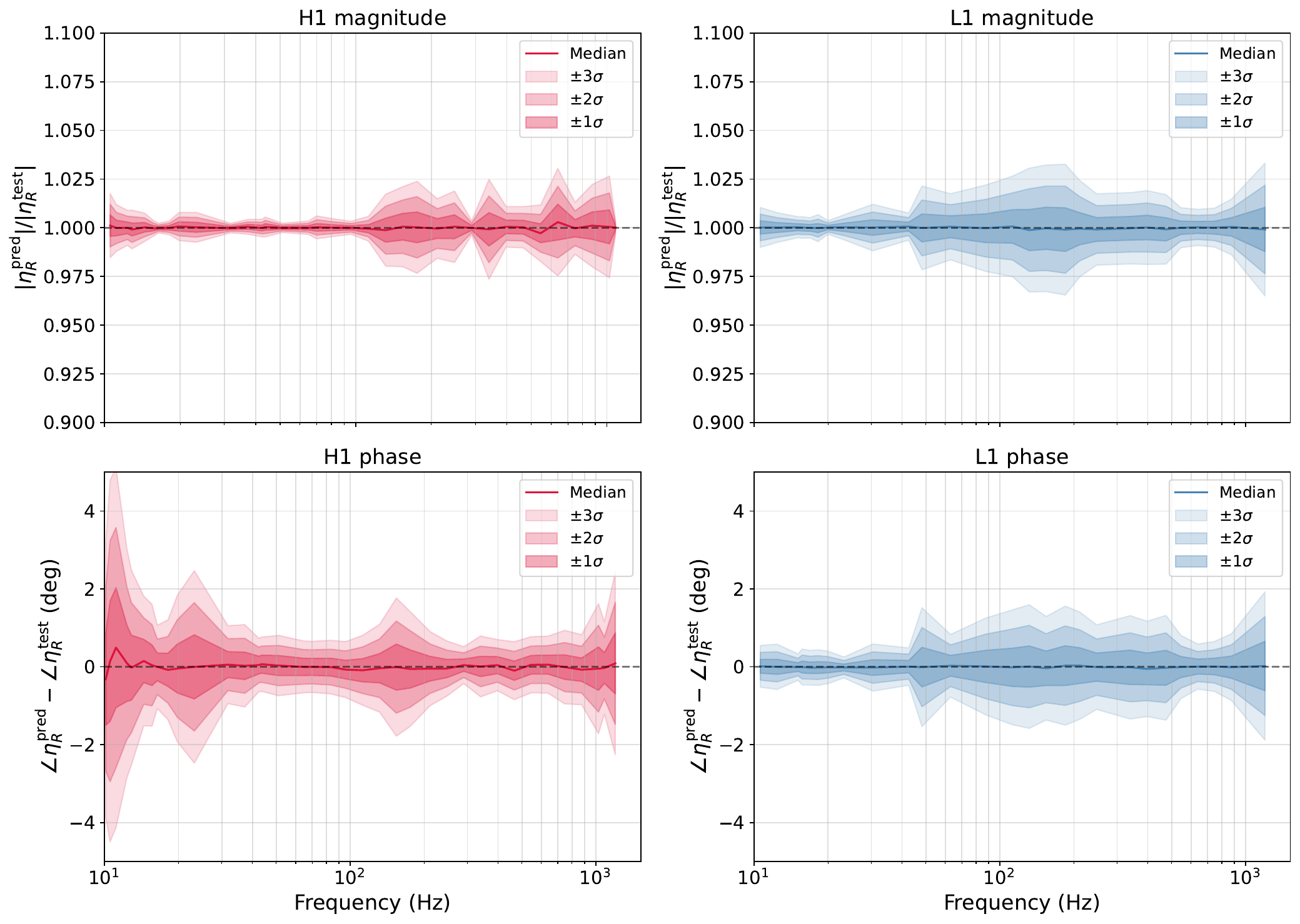}
\caption{ Prediction errors in calibration systematic  uncertainty, $\eta_{_{R}}$, for both H1 (red) and L1 (blue) detectors. An augmented training set is constructed from  $\eta_{_R}$ curves drawn from the statistical distribution of the O4 swept-sine measurements.  A held-out 10\,\% of measurement data was rotated in a round-robin approach, with a new training set generated from the remaining 90\,\% data with the KDE method each time. CURNN was trained and tested on each resulting split. The top panels demonstrate the aggregated prediction errors in magnitude of $\eta_{_{R}}$ while the bottom panels demonstrate the difference in phase of $\eta_{_{R}}$ in degrees. }
\label{fig:KDE_roundrobin}
\end{center}
\end{figure}

As mentioned before, the third training dataset was synthesized from calibration error curves drawn from the statistical distribution of the O4 swept-sine measurements. 
To simulate a realistic training scenario in which CURNN is trained on past calibration uncertainty measurements to predict current ones, we held out 10\,\% of the measurements as a test set and generated the augmented training set from the remaining 90\,\%.  This ensures that no information from the test set is present in the training set, but it also limits the test set to a small fraction of the data.  
To make use of all the measurements, we adopted a round-robin approach: the held-out 10\,\% was rotated, a new training set was generated with the KDE method each time, and CURNN was trained and tested on each resulting split.
The prediction errors from all splits were then aggregated to produce the statistics shown in figure \ref{fig:KDE_roundrobin}. 

The round robin technique on the KDE-augmented dataset yields the best results, which is expected.
While the third training dataset does yield the most accurate calibration error predictions, more work is required to determine if the O4 swept-sine Pcal measurements are representative of the systematic calibration error present throughout observing.
The results of the model performance trained on all three datasets and tested on the O4 swept-sine measurements are also summarized in \tref{tab:KeyResults}.

\begin{table}[ht]
\caption{Key results -  Prediction error between the neural network output and the swept-sine systematic error measurements for three different training data sets. The maximum median prediction error in magnitude (\%) and phase (degrees) with $\pm$~1\,$\sigma$ uncertainty at that frequency are reported. }
\vspace{0.07in}
\begin{indented}
\item[]
\begin{tabular}{ C{3cm} C{2cm} C{2cm} C{2.5cm} C{2cm} }
    \toprule[1.0pt]
    \bf{Data} &  \multicolumn{2}{c}{\bf H1 } &  \multicolumn{2}{c}{\bf L1 } \\
     & \bf mag (\%) & \bf phase (deg.) & \bf mag (\%) & \bf phase (deg.)\\
    \midrule[0.2pt]
     \textbf{pyDARM} data & ${-3.4\pm1.8}$ & ${-3\pm0.6}$ & ${1\pm0.28}$ & ${-0.45\pm0.4}$ \\
     O4 unc. data & ${1.3\pm0.9}$ &  ${-2.7\pm0.4}$ & ${0.3\pm0.75}$ & ${-0.3\pm+0.4}$   \\
     KDE round-robin data & ${0.01\pm0.9}$ &  ${0.5\pm1.4}$  & ${-0.01\pm1.0}$ & ${-0.06\pm0.4}$  \\
    \bottomrule[1.0pt] 
\\
\end{tabular}
\end{indented}
\label{tab:KeyResults}
\end{table}

\section{Conclusions and future plans}
\label{sec:Conc}

In this paper, we have established CURNN's ability to reproduce calibration systematic error curves when tested on measurements performed throughout the O4 run. 
Since neural networks are heavily impacted by the dataset used to train the model, we constructed three different data sets for our study. 
The maximum and minimum values of the median error in predicting the calibration systematic error are tabulated in \tref{tab:KeyResults}.
CURNN learns best when the training dataset is augmented from the swept-sine measurements using the KDE method. 
The prediction errors in this case are $\leq 0.1\,\%$ in magnitude and $\leq 0.1$ degrees in phase.

In between model updates, this method allows us to estimate the systematic error more accurately, enabling calibration with higher accuracy than the existing calibration method.
Additionally, since this neural network model uses the measured systematic error at Pcal line frequencies as its input, this method can also be used as a tool to investigate the optimum Pcal line placement to provide better calibration.
If CURNN is implemented into the main calibration pipeline in upcoming observing runs, it could facilitate strain reconstruction with higher accuracy without adding to its latency.

\section*{Acknowledgements}

The authors are grateful for the helpful consultations and review of this work provided by collaborators Louis Dartez, Matthew Carney, and members of the LIGO calibration working group and for the careful review of the paper by Ling Sun. 

This material is based upon work supported by NSF's LIGO Laboratory which is a major facility fully funded by the National Science Foundation (NSF).
LIGO was constructed by the California Institute of Technology and Massachusetts Institute of Technology with funding from the United States NSF, and operates under cooperative agreement PHY–2309200. Advanced LIGO was built under award PHY–0823459.
The authors gratefully acknowledge the support of the United States NSF for the construction and operation of the LIGO Laboratory and Advanced LIGO as well as the Science
and Technology Facilities Council (STFC) of the United Kingdom, the Max-Planck-Society
(MPS), and the State of Niedersachsen/Germany for support of the construction of Advanced LIGO and construction and operation of the GEO600 detector. 
Additional support for Advanced LIGO was provided by the Australian Research Council (ARC).
The authors are grateful for computational resources provided by the LIGO Laboratory and supported by NSF Grants PHY-0757058 and PHY-0823459.
The authors are grateful for computational resources provided by the LIGO Laboratory and supported by NSF grants PHY-0757058 and PHY-0823459.
The authors are supported by NSF grants PHY-2308796, PHY-2607771, and OAC-2103662.  

This paper carries LIGO document number LIGO-P2600501.

\appendix

\section{Evaluation of the neural network model}
\label{app:8020split}

\begin{figure}[ht]
\begin{center}
\includegraphics[trim= 0cm 0cm 0cm 0.5cm, clip=true, width = 0.8\textwidth]{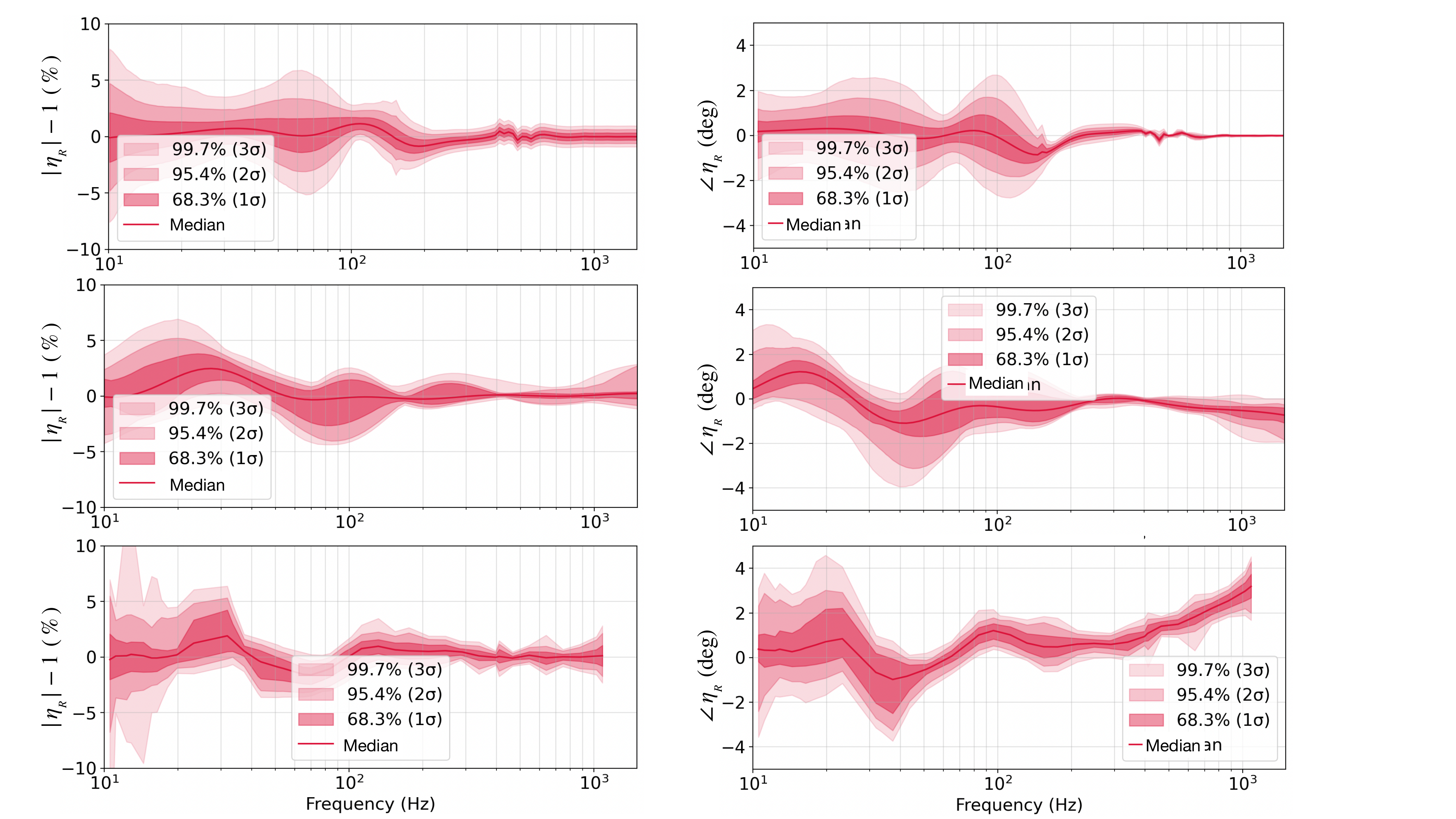}
\caption{ Training data of the residuals of magnitude in percent (left column) and phase in degrees (right column) of the complex-valued $\eta_R$ constructed three different ways for H1: \textit{Top panel} - Using \textbf{pyDARM} to generate 7,000 instances from 7 different epochs. \textit{Mid panel} - Extracting the median error from the uncertainty files generated throughout O4. \textit{Bottom panel} - Using KDE to augment the swept-sine measurements into a denser distribution.  }
\label{fig:H1Data}
\end{center}
\end{figure}

As mentioned in \sref{sec:method}, we explored three methods for generating datasets to train on CURNN. We have already shown the three different datasets constructed for L1 in \fref{fig:Data}. We constructed similar datasets for H1 as well and those are shown in \fref{fig:H1Data}.

\begin{figure}[ht]
\begin{center}
\includegraphics[trim= 0cm 0cm 0cm 0cm, clip=true, width = 0.8\textwidth]{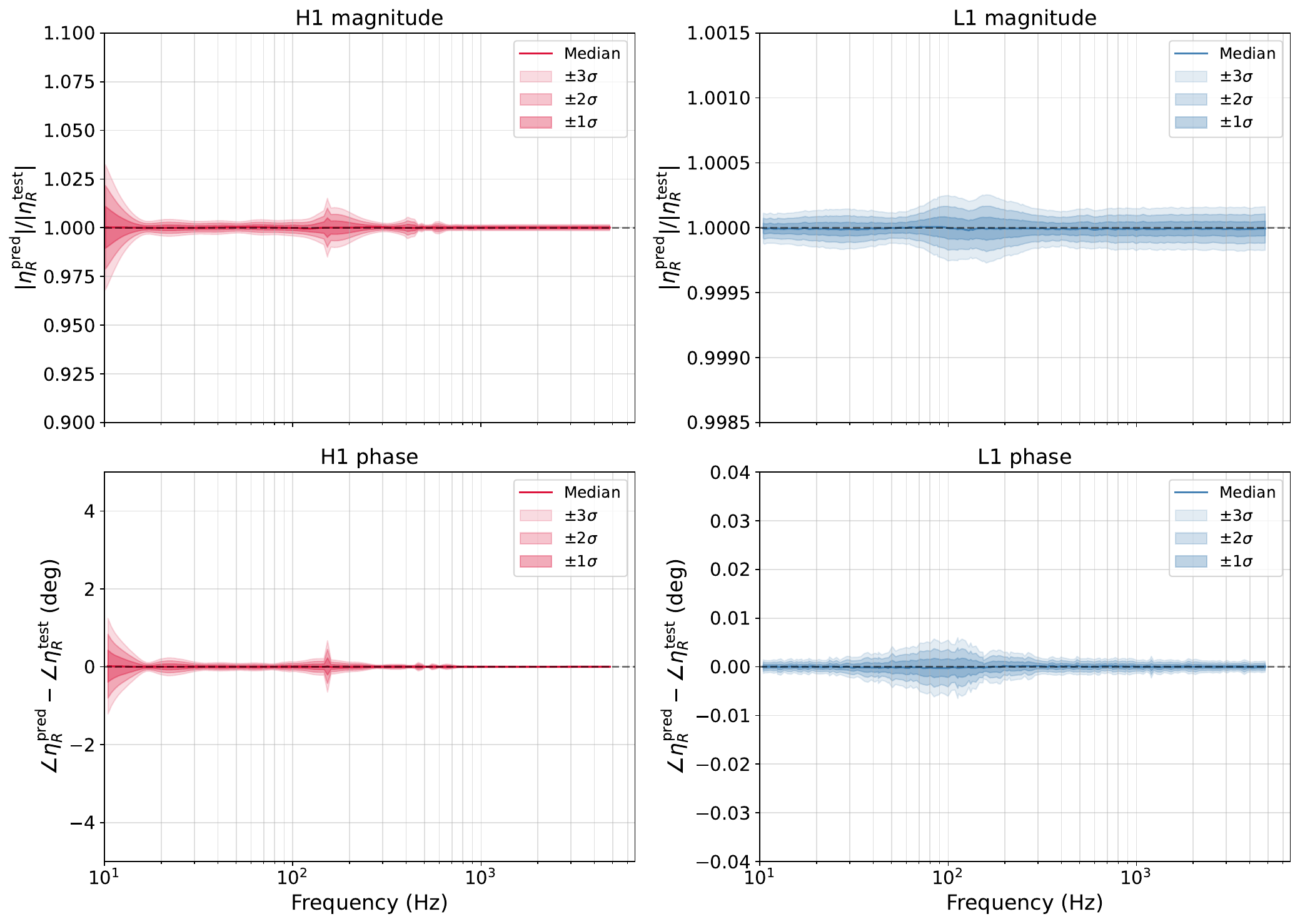}
\caption{ Prediction errors in calibration systematic  uncertainty, $\eta_{_{R}}$, for both H1 (red) and L1 (blue) detectors. A dataset simulated using \textbf{pyDARM} is split with 80\,\% of the data being used as the training set and the remaining as the testing set. The top panels demonstrate the relative error in between the predicted and testing magnitude curves of $\eta_{_{R}}$. The bottom panels demonstrate the difference between the predicted and testing sets in degrees of phase of $\eta_{_{R}}$. }
\label{fig:SimErr8020}
\end{center}
\end{figure}

\begin{figure}[ht]
\begin{center}
\includegraphics[trim= 0cm 0cm 0cm 0cm, clip=true, width = 0.8\textwidth]{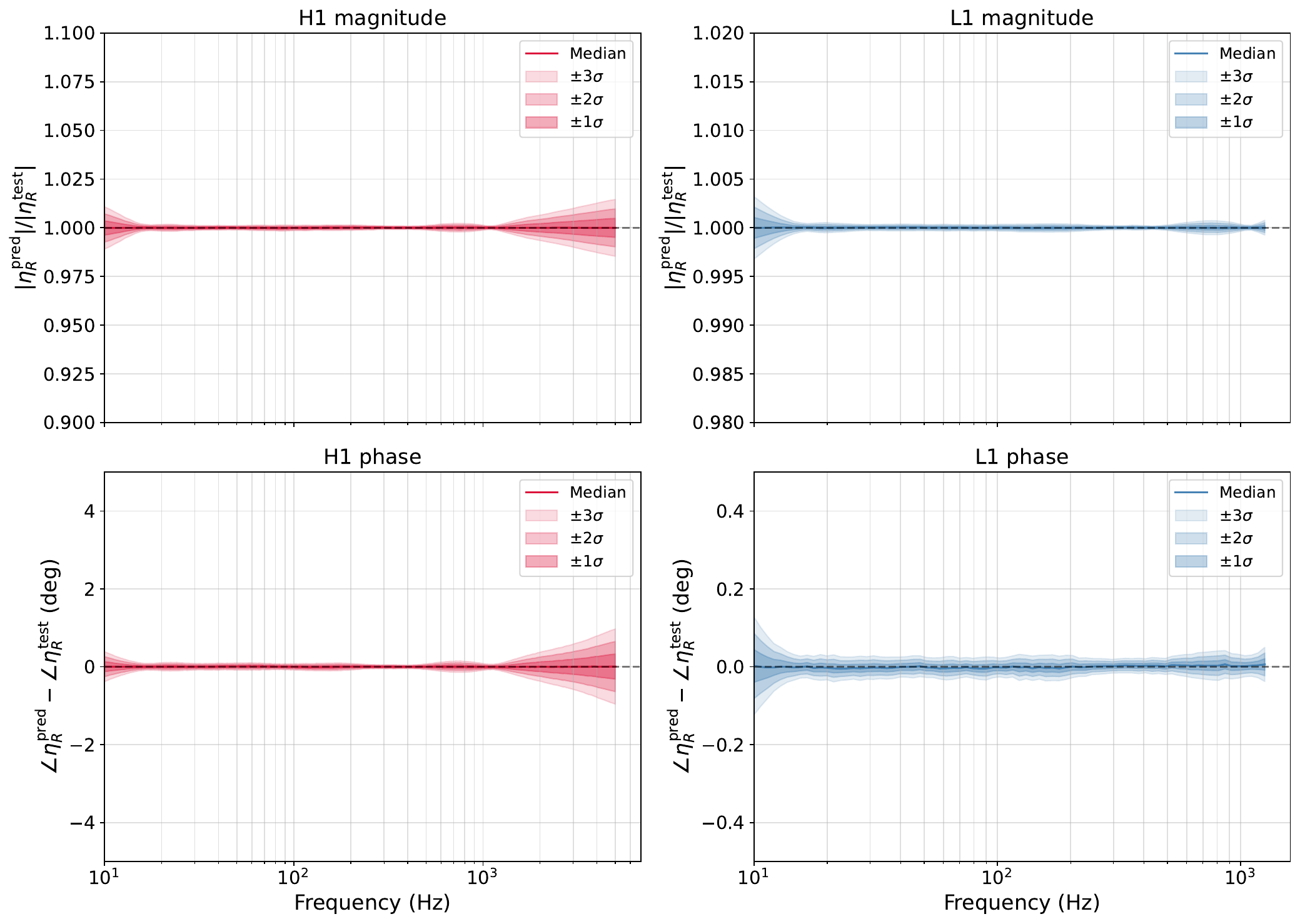}
\caption{ Prediction errors in calibration systematic  uncertainty, $\eta_{_{R}}$, for both H1 (red) and L1 (blue) detectors. The dataset is constructed by extracting the median systematic error from the hourly uncertainty files throughout the O4 run. The top panels demonstrate the relative error in between the predicted and testing magnitude curves of $\eta_{_{R}}$. The bottom panels demonstrate the difference between the predicted and testing sets in degrees of phase of $\eta_{_{R}}$.  }
\label{fig:O4_Split}
\end{center}
\end{figure}

\begin{figure}[ht]
\begin{center}
\includegraphics[trim= 0cm 0cm 0cm 0cm, clip=true, width = 0.9\textwidth]{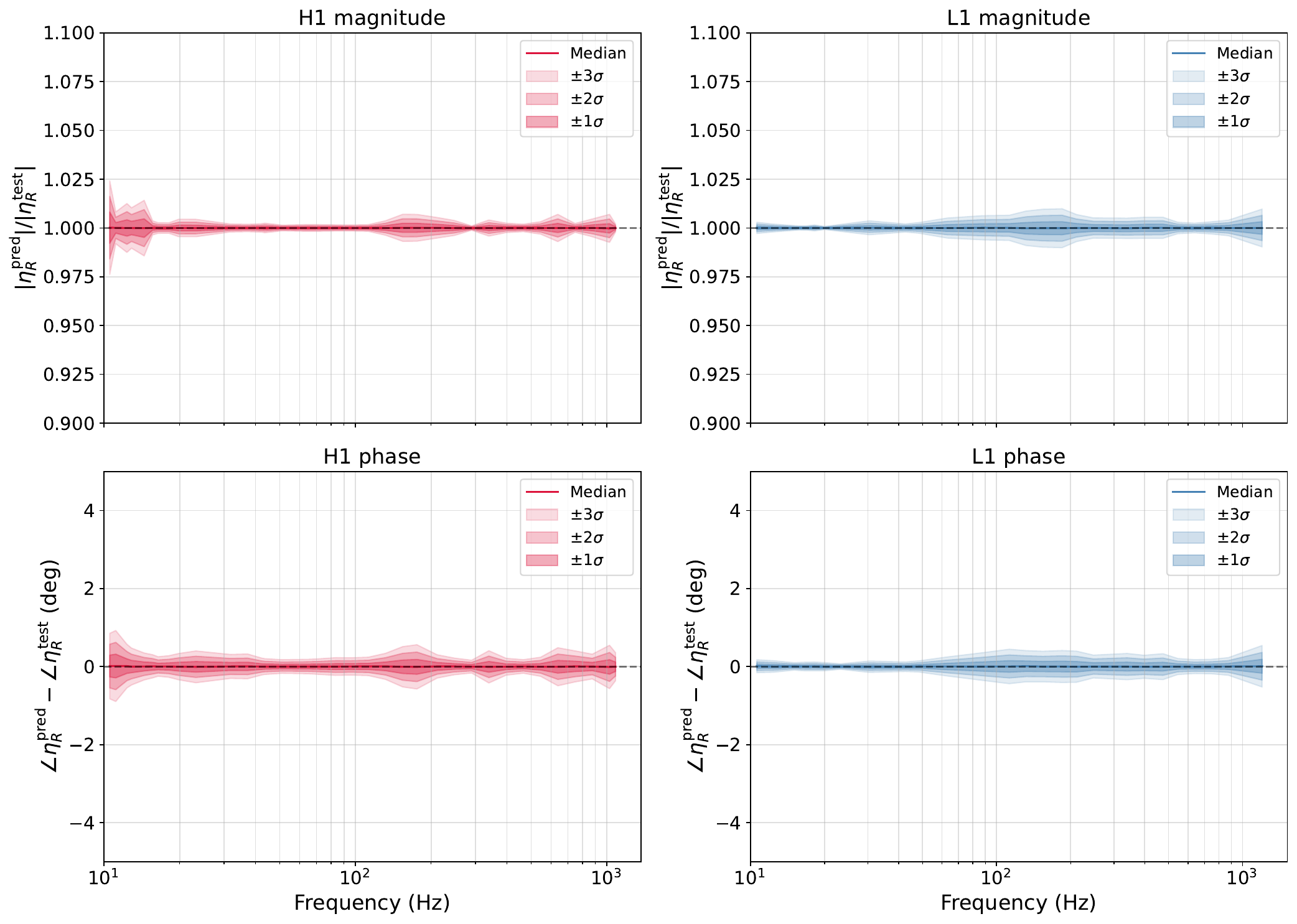}
\caption{ Prediction errors in calibration systematic  uncertainty, $\eta_{_{R}}$, for both H1 (red) and L1 (blue) detectors. A dataset constructed from the O4 swept-sine measurements tagged as `valid' using KDE method is split with 80\,\% of the data being used as the training set and the remaining as the testing set. The top panels demonstrate the relative error in between the predicted and testing magnitude curves of $\eta_{_{R}}$. The bottom panels demonstrate the difference between the predicted and testing sets in degrees of phase of $\eta_{_{R}}$.  }
\label{fig:KDE_Split}
\end{center}
\end{figure}

For trained CURNN model, we used a 20\,\% held-out testing dataset to validate how well the model was able to learn patterns present in its training data. 
In this Appendix, we present the results of training CURNN on the three different training datasets that ranges from 10\,Hz-5\,kHz and testing on a 20\,\% held-out dataset. 
Since we simulated the data, we could simulate systematic errors up to 5\,kHz.
We have, however, maintained the same y-limit in the figures \ref{fig:SimErr8020}, \ref{fig:O4_Split}, and \ref{fig:KDE_Split} when presenting these results to make it evident that the model works much better when tested on 20\,\% held-out dataset (except for L1 plots in \fref{fig:SimErr8020}, and \ref{fig:O4_Split}  where the y-limits have been purposefully altered for better visualization).

Figure \ref{fig:SimErr8020} shows the prediction errors in magnitude and phase of $\eta_{\textrm{R}}$ for H1 (red) and L1 (blue) detectors by the network when using simulated systematic error curves from \textbf{pyDARM} (training dataset \#1 described in \sref{sec:method}). 

Figure \ref{fig:O4_Split} shows the prediction errors in percent of magnitude (top) and degrees of phase (bottom) of the complex-valued $\eta_{_R}$ for both H1 (red) and L1 (blue), when using the training dataset constructed by extracting the median systematic error from the hourly uncertainty files throughout the O4 run (training dataset \#2 described in \sref{sec:method})

And finally \fref{fig:KDE_Split} shows the prediction errors in percent of magnitude (top) and degrees of phase (bottom) of the complex-valued $\eta_{_R}$ for both H1 (red) and L1 (blue), when using the training dataset constructed from the `valid' swept-sine measurements performed during O4 using the KDE method (training dataset \#3 described in \sref{sec:method})

The combined prediction error and 3-$\sigma$ uncertainty in magnitude of the complex-valued $\eta_R$ is below 2\,\% for H1 and below 3.5\,\% for L1 in the most sensitive frequency region in the worst case scenario. 
The prediction errors are higher at lower frequencies. 
The combined prediction error and 3-$\sigma$ uncertainty in phase of the complex-valued $\eta_R$ is below 1 deg for both H1 and L1 in the most sensitive frequency region. 
This demonstrates that the model can learn and reproduce the patterns in the training datasets with very minimal errors.

\section{Kernel Density Estimation for constructing dataset from swept-sine measurements}
\label{app:KDE}
As mentioned in \sref{sec:method}, one of the three datasets was constructed using Kernel Density Estimation (KDE) to augment the sparse swept-sine measurement data into denser training data. In this appendix, we explain the KDE process. 
We first interpolate the response uncertainty curves derived from swept sine measurements, which were taken on a sparse frequency grid, to construct a logarithmically spaced  frequency representation of the response uncertainty spanning $10-1200$~Hz.
We then run Principal Component Analysis (PCA) on the mean-centered uncertainty traces.
We capture at least 99.5\,\% of the total information in the traces and discard the the noisy components that contain the remaining 0.5\,\% of the variance.
We standardize the PCA space so that every chosen component has equal weight before feeding it to the Kernel Density Estimation (KDE) model. 
KDE places a small, smooth Gaussian bell curve over every single data point in the standardized PCs. 
It sums up all the individual small bell curves into a single, continuous probability landscape, where regions of many PCA components cluster together to create high-probability peaks, while empty regions form low-probability valleys. 
We then reverse the standardization and PCA steps to construct completely synthetic, statistically similar curves that constitute our dataset \#3 described in \sref{sec:method} (bottom panel of \fref{fig:Data} and \fref{fig:H1Data} for L1 and H1 respectively).

\section*{Data availability statement}

The data and code that support the findings of this study are openly available at the following URL: https://git.ligo.org/dripta.bhattacharjee/cal\_mla

\newpage
\section*{References}
\bibliographystyle{iopart-num-long.bst}
\bibliography{mla_cal}

\providecommand{\newblock}{}
\begin{thebibliography}{10}
\expandafter\ifx\csname url\endcsname\relax
  \def\url#1{{\tt #1}}\fi
\expandafter\ifx\csname urlprefix\endcsname\relax\def\urlprefix{URL }\fi
\providecommand{\eprint}[2][arXiv]{#1:\linebreak[0]#2}

\bibitem{AdvLIGO}
Aasi J {\em et~al\/} (LIGO Scientific Collaboration) 2015 Advanced {LIGO} {\em \CQG\/} {\bf 32} 074001

\bibitem{AdvVirgoPaper}
Acernese F {\em et~al\/} (Virgo Collaboration) 2015 Advanced {Virgo}: a second-generation interferometric gravitational wave detector {\em \CQG\/} {\bf 32} 024001

\bibitem{kagradet2}
Akutsu T {\em et~al\/} 2021 Overview of kagra: Detector design and construction history {\em Progress of Theoretical and Experimental Physics\/} {\bf 2021} 05A101 ISSN 2050-3911

\bibitem{GWTC5}
Abac A {\em et~al\/} (LIGO Scientific, VIRGO, KAGRA) 2026 {GWTC-5.0: Observations from the Second Part of the Fourth LIGO-Virgo-KAGRA Observing Run and Updates to the Gravitational-Wave Transient Catalog} {\em arXiv\/} (\textit{Preprint} \eprint{2605.27225})

\bibitem{LIGOO4performance}
Capote E {\em et~al\/} (LIGO Scientific Collaboration) 2025 Advanced ligo detector performance in the fourth observing run {\em Phys. Rev. D\/} {\bf 111} 062002

\bibitem{O4DetChar}
Soni S {\em et~al\/} (LIGO) 2025 {LIGO Detector Characterization in the first half of the fourth Observing run} {\em Class. Quant. Grav.\/} {\bf 42} 085016 (\textit{Preprint} \eprint{2409.02831})

\bibitem{DetNetwork}
Abbott B~P {\em et~al\/} (KAGRA, LIGO Scientific, Virgo) 2016 {Prospects for observing and localizing gravitational-wave transients with Advanced LIGO, Advanced Virgo and KAGRA} {\em Living Rev. Rel.\/} {\bf 19} 1 (\textit{Preprint} \eprint{1304.0670})

\bibitem{GW150914}
Abbott B~P {\em et~al\/} (LIGO Scientific Collaboration and Virgo Collaboration) 2016 Observation of gravitational waves from a binary black hole merger {\em Phys. Rev. Lett.\/} {\bf 116} 061102

\bibitem{GWTC5Pop}
Abac A {\em et~al\/} (LIGO Scientific, VIRGO, KAGRA) 2026 {GWTC-5.0: Population Properties of Merging Compact Binaries} {\em arXiv\/} (\textit{Preprint} \eprint{2605.27226})

\bibitem{GWTC5CosmoTGR}
Abac A {\em et~al\/} (LIGO Scientific, VIRGO, KAGRA) 2026 {GWTC-5.0: Constraints on the Cosmic Expansion Rate and Modified Gravitational-wave Propagation} {\em arXiv\/} (\textit{Preprint} \eprint{2605.27227})

\bibitem{GW250114HAL}
Abac A~G {\em et~al\/} (LIGO Scientific Collaboration and Virgo Collaboration and KAGRA Collaboration) 2025 {GW250114: Testing Hawking's Area Law and the Kerr Nature of Black Holes} {\em Phys. Rev. Lett.\/} {\bf 135} 111403 (\textit{Preprint} \eprint{2509.08054})

\bibitem{GW250114BHS}
Abac A~G {\em et~al\/} (LIGO Scientific Collaboration and Virgo Collaboration and KAGRA Collaboration) 2026 Black hole spectroscopy and tests of general relativity with gw250114 {\em Phys. Rev. Lett.\/} {\bf 136} 041403 (\textit{Preprint} \eprint{2509.08099})

\bibitem{GW170817}
Abbott B~P {\em et~al\/} (LIGO Scientific Collaboration and Virgo Collaboration) 2017 Gravitational waves and gamma-rays from a binary neutron star merger: {GW}170817 and {GRB} 170817a {\em Astrophys.\,J.\,Lett.\/} {\bf 848} L13

\bibitem{planck}
Aghanim N {\em et~al\/} (Planck Collaboration) 2018 Planck 2018 results. {VI}. cosmological parameters {\em A\&A \textnormal{accepted}\/} (\textit{Preprint} \eprint{1807.06209})

\bibitem{shoes}
Riess A~G, Macri L~M, Hoffmann S~L {\em et~al\/} 2016 A 2.4\,\% determination of the local value of the {H}ubble constant {\em ApJ\/} {\bf 826} 56

\bibitem{hubble}
Abbott B~P {\em et~al\/} (LIGO Scientific Collaboration and Virgo Collaboration) 2021 A gravitational-wave measurement of the {H}ubble constant following the second observing run of {A}dvanced {LIGO}-{V}irgo {\em ApJ\/} {\bf 909} 218

\bibitem{astrocal}
Abac A~G, Abouelfettouh I, Acernese F {\em et~al\/} 2026 {GW240925} and {GW250207}: {A}strophysical calibration of {G}ravitational {W}ave {D}etectors {\em Phys.\ Rev.\ Lett.\/} {\bf 137} 071401

\bibitem{GW150914Cal}
Abbott B~P {\em et~al\/} (LIGO Scientific Collaboration) 2017 Calibration of the advanced ligo detectors for the discovery of the binary black-hole merger gw150914 {\em Phys. Rev. D\/} {\bf 95} 062003 (\textit{Preprint} \eprint{1602.03845})

\bibitem{Tuyenbayev:2017tdcf}
Tuyenbayev D, Karki S, Betzwieser J, Cahillane C, Goetz E, Izumi K, Kandhasamy S, Kissel J~S, Mendell G, Wade M, Weinstein A~J and Savage R~L 2017 Improving ligo calibration accuracy by tracking and compensating for slow temporal variations {\em Class. Quant. Grav.\/} {\bf 34} 015002 (\textit{Preprint} \eprint{1608.05134})

\bibitem{Viets:2018hoft}
Viets A~D {\em et~al\/} 2018 Reconstructing the calibrated strain signal in the advanced ligo detectors {\em Class. Quant. Grav.\/} {\bf 35} 095015 (\textit{Preprint} \eprint{1710.09973})

\bibitem{Wade:2022tdfilters}
Wade M, Viets A~D, Chmiel T, Stover M and Wade L 2023 Improving ligo calibration accuracy by using time-dependent filters to compensate for temporal variations {\em Class. Quant. Grav.\/} {\bf 40} 035001 (\textit{Preprint} \eprint{2207.00621})

\bibitem{CalO1O2}
Cahillane C {\em et~al\/} 2017 Calibration uncertainty for advanced ligo's first and second observing runs {\em Phys.\,Rev.\,D\/} {\bf 96} 102001

\bibitem{LilliO3systematic}
Sun L, Goetz E, Kissel J~S {\em et~al\/} 2020 Characterization of systematic error in {A}dvanced {LIGO} calibration {\em \CQG\/} {\bf 37} 225008

\bibitem{NEWRAD}
Bhattacharjee D, Savage R~L, Bajpai R {\em et~al\/} 2024 Calibrating the global network of gravitational wave observatories via laser power calibration at {NIST} and {PTB} {\em Metrologia\/} {\bf 61} 054002

\bibitem{O3PcalPaper}
Bhattacharjee D, Lecoeuche Y, Karki S {\em et~al\/} 2020 Fiducial displacements with improved accuracy for the global network of gravitational wave detectors {\em Class. Quantum Grav.\/} {\bf 38} 015009

\bibitem{RSIpaper}
Karki S, Tuyenbayev D, Kandhasamy S {\em et~al\/} 2016 The {A}dvanced {LIGO} photon calibrators {\em \RSI\/} {\bf 87} 114503

\bibitem{Wade:2025tgt}
Wade M, Betzwieser J, Bhattacharjee D, Dartez L, Goetz E, Kissel J, Sun L, Viets A, Carney M, Makelele E and Wade L 2025 {Toward Low-Latency, High-Fidelity Calibration of the LIGO Detectors with Enhanced Monitoring Tools} {\em Class. Quant. Grav.\/} {\bf 42} 215016 (\textit{Preprint} \eprint{2508.08423})

\bibitem{MaddiePaper}
Wade M, Betzwieser J, Bhattacharjee D {\em et~al\/} 2025 Toward low-latency, high-fidelity calibration of the ligo detectors with enhanced monitoring tools {\em Class. Quantum Grav.\/} {\bf 42} 215016

\bibitem{pydarm}
Goetz E, Dartez L and Rollins J 2022 {pyDARM} \urlprefix\url{https://doi.org/10.5281/zenodo.6609320}

\bibitem{O4data}
Abac A~G, Abouelfettouh I, Acernese F {\em et~al\/} (The LIGO Scientific Collaboration and the Virgo Collaboration and the KAGRA Collaboration) 2026 {O}pen {D}ata from {LIGO}, {V}irgo, and {KAGRA} through the {F}irst {P}art of the {F}ourth {O}bserving {R}un {\em ApJ\/} {\bf 1004} 232 (\textit{Preprint} \eprint{2605.27090})

\bibitem{O4uncert}
{LIGO}, {Virgo}, {KAGRA}, {C}alibration {\em et~al\/} 2026 {LIGO}, {V}irgo and {KAGRA} {C}alibration {U}ncertainty ({O4}) {\em LIGO\/} \urlprefix\url{https://dcc.ligo.org/LIGO-T2500288/public}

\bibitem{ANNs}
Haykin S 2009 {\em Neural Networks and Learning Machines\/} 3rd ed (Prentice Hall)

\bibitem{TensorFlow}
Abadi M, Agarwal A, Barham P {\em et~al\/} 2015 {{TensorFlow}: Large-Scale Machine Learning on Heterogeneous Systems} software available from tensorflow.org \urlprefix\url{https://www.tensorflow.org/}

\bibitem{keras}
Chollet F {\em et~al\/} 2015 Keras \url{https://keras.io}

\bibitem{KDE}
Silverman B~W 1986 {\em Density Estimation for Statistics and Data Analysis\/} (Chapman and Hall/CRC)

\bibitem{kerastuner}
O'Malley T, Bursztein E, Long J, Chollet F, Jin H, Invernizzi L {\em et~al\/} 2019 Keras {Tuner} \url{https://github.com/keras-team/keras-tuner}

\end{thebibliography}
\end{document}